\documentclass[prl,twocolumn,superscriptaddress]{revtex4-2} 
\usepackage{mathrsfs}
\usepackage{amsfonts}
\usepackage{amsmath}
\usepackage{amssymb}
\usepackage{graphicx,subfigure}
\usepackage{bm}
\usepackage{color}
\usepackage[normalem]{ulem}
\usepackage{dcolumn} 
\usepackage[table]{xcolor}
\usepackage{float}
\usepackage{tabularx}
\usepackage{hyperref}
\newcommand{\ket}[1]{|#1\rangle}
\newcommand{\bra}[1]{\langle #1|}

\begin{document}

\title{Emergence of geometric phases in sequential weak measurements} 

\author{Isabela Dias}
\affiliation{Institute of Physics, University of São Paulo, 05314-970 São Paulo, Brazil}
\affiliation{Department of Physics and Astronomy, Uppsala University, Box 526, Se-751 20 Uppsala, Sweden}

\author{Erik Sj\"oqvist}
\affiliation{Department of Physics and Astronomy, Uppsala University, Box 526,
Se-751 20 Uppsala, Sweden}

\date{\today}

\begin{abstract}
The emergence of geometric phases in arbitrarily long sequences of weakly measured projectors is demonstrated. We show that a single sequence of weak measurements of rank-one projectors provides access to a family of distinct geometric phases. Mixed correlations of complex pointer operators and their Hermitian conjugates selectively probe the interference between alternative measurement histories, whose relative phases correspond to geometric phases associated with closed loops determined by partitions of the measurement sequence.
\end{abstract}

\maketitle

\textit{Introduction.}---Pancharatnam \cite{pancharatnam56} revealed that the interference of two light waves can acquire a geometric phase (GP) determined by the sequences of polarization filters through which they pass. Independently, Berry \cite{berry84} discovered a GP arising from adiabatic evolution of a quantum state, a result subsequently generalized to nonadiabatic evolution by Aharonov and Anandan \cite{aharonov87}. The connection between Pancharatnam's optical phase and the GP in quantum mechanics was recognized \cite{ramaseshan86,berry87}, establishing a link between two initially independent findings. While Refs.~\cite{berry84,aharonov87} focused on continuous quantum evolution, Pancharatnam's original insight points to a different setting: discrete sequences of projective filtering measurements, where geometry emerges through successive state projections \cite{samuel88,benedict89}.

The two-state vector formalism provides a time-symmetric description of quantum systems based on pre- and post-selection \cite{aharonov64}. Within this framework, weak measurements, implemented through sufficiently weak system-pointer interactions to minimize measurement back-action, give rise to weak values and associated amplification effects \cite{aharonov88,dressel15,niu23,hallaji17}. Lundeen and Resch \cite{lundeen05} demonstrated that correlations between independent measurement pointers provide access to higher-order joint weak values, whereas simultaneous interactions yield symmetrized operator products for noncommuting observables. Subsequently, Mitchison {\it et al.} \cite{mitchison07} developed the concept of sequential weak measurements, in which successive weak interactions are registered by distinct measurement pointers, whose correlations provide access to sequential weak values.

While the GP of individual weak measurements has been examined \cite{sjoqvist06}, its extension to arbitrary sequences of weakly measured projectors, without intermediate projective filtering, has remained an open problem. Here, we establish a general relation between sequential pointer correlations and the GP. Specifically, we show that a particular complex correlation function of $N$ independently weakly coupled measurement pointers is proportional to the sequential weak value of the full projector sequence. The phase of this correlation provides direct access to the GP associated with the corresponding closed loop in projective Hilbert space. Furthermore, mixed correlations of complex pointer observables and their Hermitian conjugates provide access to a family of GPs associated with different partitions of the measurement sequence. 

\textit{Measurement protocol.}---Consider an ensemble of quantum systems prepared in the pre-selected state $\ket{\Psi_{\rm i}}$, each sequentially coupled to $N$ independent measurement devices. The $j$th device is characterized by a pointer position $q_j$ and its conjugate momentum $p_j=-i\partial/\partial q_j$ (we set $\hbar=1$ throughout). In the pointer position representation, the initial state of the system and measurement devices is
\begin{eqnarray}
\ket{\Psi_{\rm i}}\prod_{j=1}^N\phi(q_j).
\end{eqnarray}
We assume that all pointers are initially prepared in identical, real-valued wave functions $\phi(q) = \langle q \ket{\phi}$ with vanishing mean position and momentum. Consequently,
\begin{eqnarray}
\langle q_j\rangle_{\phi} & = & \langle p_j\rangle_{\phi}=0,
\nonumber \\
\langle p_j^2\rangle_{\phi} & = & v, \quad 
\langle q_jp_j\rangle_{\phi} = \langle p_jq_j\rangle_{\phi}^{\ast} = \frac{i}{2},
\label{eq:assump}
\end{eqnarray}
where the subscript $\phi$ denotes expectation values evaluated with respect to the initial pointer state.

The interaction between the system and the $j$th measurement device is governed by the Hamiltonian
\begin{eqnarray}
H_j(t)=\gamma(t)p_j\otimes\mathcal{P}_j,
\end{eqnarray}
where $\mathcal{P}_j$ is a one-dimensional (rank-1) projector and $\gamma(t)$ determines the temporal profile of the interaction. The integrated coupling strength is $g=\int\gamma(t)dt$.

Following the sequential interactions, the system is post-selected in the state $\ket{\Psi_{\rm f}}$, with $\langle\Psi_\mathrm{f}\ket{\Psi_\mathrm{i}} \neq 0$, yielding the unnormalized state of the measurement devices
\begin{eqnarray}
\ket{\Phi}=
\bra{\Psi_{\rm f}}
e^{-igp_N\mathcal{P}_N}\cdots
e^{-igp_1\mathcal{P}_1}
\ket{\Psi_{\rm i}}\ket{\Phi_0},
\label{eq:wf}
\end{eqnarray}
where $\ket{\Phi_0}=\bigotimes_{j=1}^N\ket{\phi}_j$. 

Expanding Eq.~\eqref{eq:wf} in the weak-coupling regime, the post-selected pointer state, normalized by the overlap between the pre- and post-selected system states, becomes
\begin{eqnarray}
\frac{\ket{\Phi}}{\langle \Psi_{\rm f} \ket{\Psi_{\rm i}}}
 & = &\Big[ 1-ig\sum_jp_j(\mathcal{P}_j)_w
\nonumber\\
& & -g^2\sum_{j>k}p_jp_k
(\mathcal{P}_j\mathcal{P}_k)_w
+\cdots
\nonumber \\
& & +(-ig)^Np_1\cdots p_N
(\mathcal{P}_N\cdots\mathcal{P}_1)_w + \cdots \Big] \ket{\Phi_0}, 
\nonumber \\ 
\label{eq:expansion}
\end{eqnarray}
where
\begin{eqnarray}
(\cdot)_w = \frac{\bra{\Psi_{\rm f}} \cdot 
\ket{\Psi_{\rm i}}}{\langle \Psi_{\rm f} 
\ket{\Psi_{\rm i}}}
\label{eq:seqwv}
\end{eqnarray}
denotes the weak value.

The key observation is that the complex pointer observable
\begin{eqnarray}
a_j=q_j+\frac{i}{2v}p_j
\end{eqnarray}
satisfies
\begin{eqnarray}
\langle a_j\rangle_\phi=0,\qquad
\langle a_jp_j\rangle_\phi=i,\qquad
\langle p_ja_j\rangle_\phi=0.
\label{eq:pointer_identities}
\end{eqnarray}
These properties play a central role in extracting the sequential geometric phase from correlations of the measurement pointers, as established by the following theorem. 

\textit{Theorem.}---For the sequential measurement protocol described above, in the weak-coupling limit,
\begin{eqnarray}
\left\langle\prod_{j=1}^Na_j\right\rangle = g^N(\mathcal{P}_N \cdots \mathcal{P}_1)_w + O(g^{N+1}).
\label{eq:main_theorem}
\end{eqnarray}
For nonzero $(\mathcal{P}_N \cdots \mathcal{P}_1)_w$, the GP associated with the closed loop $\mathcal{L}: \textrm{i} \rightarrow 1 \rightarrow \cdots \rightarrow N \rightarrow \textrm{f} \rightarrow \textrm{i}$ in projective Hilbert space is therefore
\begin{eqnarray}
\Gamma_{\textrm{i},1,\ldots,N,\textrm{f}} = \lim_{g \rightarrow 0^+}
\arg \left\langle \prod_{j=1}^N a_j \right\rangle.
\label{eq:geometric_phase}
\end{eqnarray}

\textit{Proof.}---Let
\begin{eqnarray}
K(g)=\frac{\bra{\Psi_{\rm f}}
e^{-igp_N\mathcal P_N}\cdots e^{-igp_1\mathcal P_1}
\ket{\Psi_{\rm i}}}{\langle\Psi_{\rm f} \ket{\Psi_{\mathrm{i}}}},
\end{eqnarray}
so that the post-selected pointer state is proportional to $K(g)\ket{\Phi_0}$. Its correlation is
\begin{eqnarray}
\left\langle \prod_{j=1}^Na_j \right\rangle & = & 
\frac{\langle K^\dagger(g) \left( \prod_j a_j \right) K(g)\rangle_{\Phi_0}}
{\langle K^\dagger(g)K(g)\rangle_{\Phi_0}}.
\end{eqnarray}
Expanding the numerator, each term is characterized by two subsets $T,S\subseteq\{1,\ldots,N\}$, corresponding to interactions on the bra and ket sides, respectively: 
\begin{eqnarray}
 & & \langle K^\dagger(g) \left( \prod_j a_j \right) 
K(g)\rangle_{\Phi_0}   
\nonumber \\ 
 & = & \sum_{T,S}
(ig)^{|T|}(-ig)^{|S|}
(\mathcal P_T)_w^{\ast} (\mathcal P_S)_w
\nonumber \\
 & & \times \left\langle
\prod_{j\in T}p_j\prod_{j=1}^Na_j
\prod_{k\in S}p_k
\right\rangle_{\Phi_0} + O(g^{N+1}) ,
\end{eqnarray}
where $(\mathcal P_S)_w$ denotes the weak value of the chronologically ordered projector product associated with $S$, and $(\mathcal P_\emptyset)_w=1$. Since the initial pointer states are independent, the expectation value factorizes into single-pointer averages. Note that the subsets $T$ and $S$ are not necessarily disjoint, since the same pointer may contribute through interactions on both the bra and ket sides. The identities $\langle a_j\rangle_{\phi}=0$ and $\langle p_ja_j\rangle_{\phi}=0$ impose, respectively, the conditions $T\cup S=\{1,\ldots,N\}$ and $T\subseteq S$ for a nonvanishing contribution. Thus, terms with  $T \neq \emptyset$ are of order $g^{N+|T|}$ and at leading order only  $T=\emptyset$, $S=\{1,\ldots,N\}$ survives: every pointer is shifted exactly once, on the ket side. Using $\langle a_jp_j\rangle_{\phi}=i$, we obtain
\begin{eqnarray} 
 & & \langle K^\dagger(g) \left( \prod_j a_j \right) 
K(g)\rangle_{\Phi_0}   
\nonumber \\ 
& = & (-ig)^N (\mathcal P_N\cdots\mathcal P_1)_w
\prod_{j=1}^N\langle a_jp_j\rangle_{\phi} + O(g^{N+1})
\nonumber \\ 
 & = & g^N(\mathcal P_N\cdots\mathcal P_1)_w + O(g^{N+1}).
\end{eqnarray} 
The normalization denominator satisfies
\begin{eqnarray}
\langle K^\dagger(g)K(g)\rangle_{\Phi_0} = 1+O(g^2) , 
\end{eqnarray}
since $\langle p_j\rangle_{\phi}=0$. Thus,
\begin{eqnarray}
\left\langle \prod_{j=1}^Na_j \right\rangle
=g^N(\mathcal P_N\cdots\mathcal P_1)_w
+O(g^{N+1}),
\end{eqnarray}
which proves Eq.~\eqref{eq:main_theorem}.

Writing $\mathcal P_j=\ket{\psi_j}\bra{\psi_j}$ gives
\begin{eqnarray}
(\mathcal P_N\cdots\mathcal P_1)_w = 
\frac{\langle\Psi_{\rm f} \ket{\psi_N}
\langle \psi_N \ket{\psi_{N-1}} \cdots
\langle\psi_1 \ket{\Psi_{\rm i}}}
{\langle\Psi_{\rm f}\ket{\Psi_{\rm i}}}.
\end{eqnarray}
Multiplication by $\langle\Psi_{\rm i} \ket{\Psi_{\mathrm{f}}}/\langle\Psi_{\rm i} \ket{\Psi_{\mathrm{f}}}$ shows that its phase equals that of the Bargmann invariant associated with the closed sequence $\textrm{i} \rightarrow 1 \rightarrow \cdots \rightarrow N \rightarrow \textrm{f} \rightarrow \textrm{i}$, which is precisely the GP for this sequence of quantum states \cite{mukunda93}. Consequently, for $g>0$,
\begin{eqnarray}
\lim_{g\rightarrow0^+}
\arg\left\langle\prod_{j=1}^Na_j\right\rangle
=\Gamma_{\textrm{i},1,\ldots,N,\textrm{f}} 
\end{eqnarray}
thereby completing the proof.

\textit{Geometric phases associated with different partitions.}---The selection mechanism underlying the theorem has a natural interpretation in terms of interference between the position and momentum components of $a_j$: their contributions to $\langle a_jp_j\rangle_\phi$ add constructively whereas those to $\langle p_ja_j\rangle_\phi$ cancel. Consequently, the ket-side contribution survives, whereas the bra-side contribution is suppressed. Conversely, the Hermitian-conjugate observable $a_j^{\dagger}$ reverses this selection mechanism. For real initial pointer wave functions, the corresponding identities are
\begin{eqnarray}
\langle a_j^\dagger p_j\rangle_\phi&=&0,\qquad
\langle p_ja_j^\dagger\rangle_\phi=-i.
\label{eq:conjugate_identities}
\end{eqnarray}
Together with the identities in Eq.~\eqref{eq:pointer_identities}, these imply that $a_j$ selects interactions on the ket side, whereas $a_j^{\dagger}$ selects interactions on the bra side. Since the pointers are independent, these selection rules act independently on each measurement device. 
By choosing between $a_j$ and $a_j^\dagger$ for each pointer, one can therefore select different combinations of interactions on the ket and bra sides of the post-selected amplitude. The surviving term is the interference between the histories associated with the ket- and bra-side insertions. This provides an interference-assisted mechanism for accessing different measurement histories and their associated GPs.

To make this selection explicit, let
$C\subseteq\{1,\ldots,N\}$ be an arbitrary subset and
$\overline C$ its complement. Our main result concerns these mixed selections. We define the mixed pointer
correlation
\begin{eqnarray}
A_C = \prod_{j\in C}a_j^{\dagger} 
\prod_{j\in\overline C}a_j ,
\label{eq:mixed_observable}
\end{eqnarray}
which associates each pointer with either the ket-side or the bra-side selection rule. Using Eqs.~\eqref{eq:pointer_identities} and \eqref{eq:conjugate_identities}, we obtain 
\begin{eqnarray}
\langle A_C\rangle & = & g^N 
\left(\overleftarrow{\prod_{j\in C}}
\mathcal{P}_j\right)_{\! \! w}^{\! \! \ast} 
\left(\overleftarrow{\prod_{j\in\overline C}}
\mathcal{P}_j\right)_{\! \! w} + O(g^{N+1}), 
\label{eq:mixed_correlation}
\end{eqnarray}
where the projector ordering within each subset is inherited from the original measurement sequence. This selection mechanism can be understood in terms of interference between alternative measurement histories,  in which the post-selected amplitude contains different sequences of projector insertions. This connection is reminiscent of the consistent (or decoherent) histories framework, where the suppression of interference between alternative histories determines whether they can be consistently assigned independent probabilities \cite{griffiths84,gellmann90}. In our setting, the mixed pointer correlations provide an operational means of accessing the interference between selected pairs of histories, allowing its complex phase to be experimentally reconstructed. This interpretation is also related to the path-amplitude formulation of sequential weak measurements developed by Mitchison {\it et al.} \cite{mitchison07}, in which sequential weak values are expressed in terms of normalized amplitudes associated with different measurement paths. Our approach extends this perspective by providing access to the interference between pairs of such paths through suitably chosen pointer correlations. 

For one-dimensional projectors, the product of weak values
in Eq.~\eqref{eq:mixed_correlation} is proportional to a
Bargmann invariant, with a real positive normalization
factor determined by the pre- and post-selected states.
Provided that all consecutive state overlaps along the
corresponding closed sequence are nonzero, the associated
GP is well defined and can be reconstructed from the
mixed pointer correlation as
\begin{eqnarray}
\Gamma_C
&=&\lim_{g\rightarrow0^+}\arg \left\langle A_C \right\rangle
\nonumber\\
&=&\arg\left[
\left(\overleftarrow{\prod_{j\in C}}
\mathcal{P}_j\right)_{\!w}^{\!*}
\left(\overleftarrow{\prod_{j\in\overline C}}
\mathcal{P}_j\right)_{\!w}
\right] . 
\label{eq:mixed_phase}
\end{eqnarray}
It corresponds to the closed sequence that runs from $\ket{\Psi_{\rm i}}$ through the projectors in $\overline C$ in chronological order to $\ket{\Psi_{\rm f}}$, and returns to $\ket{\Psi_{\rm i}}$ through those in $C$ in reverse chronological order. Thus, different partitions of the measurement sequence give rise to distinct GPs accessible through mixed pointer correlations.

For example, for $N=3$ and $C=\{2\}$, one obtains $\left\langle A_{\{2\}} \right\rangle = g^3(\mathcal{P}_2)_w^{\ast} (\mathcal{P}_3 \mathcal{P}_1)_w$, whose phase corresponds to the loop $\textrm{i} \rightarrow 1 \rightarrow 3 \rightarrow \textrm{f} \rightarrow 2 \rightarrow \textrm{i}$. In contrast, $C=\emptyset$ gives the conventional loop $\textrm{i} \rightarrow 1 \rightarrow 2 \rightarrow 3 \rightarrow \textrm{f} \rightarrow \textrm{i}$. These phases need not coincide. For a qubit, the corresponding sequences define different closed geodesic polygons on the Bloch sphere, whose GPs are determined by their oriented solid angles. 

The original result is recovered for $C=\emptyset$, whereas $C=\{1,\ldots,N\}$ gives the complex-conjugate sequential weak value. More generally, complementary partitions satisfy
\begin{eqnarray}
\Gamma_{\overline C}=-\Gamma_C .
\label{eq:sumrule}
\end{eqnarray}
Hence, the $2^N$ mixed correlations form $2^{N-1}$ complementary pairs, with each pair corresponding to complex-conjugate correlations and opposite-sign geometric phases. Thus, up to sign, the partitions give at most $2^{N-1}$ distinct geometric phases associated with the different partitions of the measurement sequence. 

\textit{Example: three-pointer readout.}---We now consider the experimental reconstruction of the GPs associated with different partitions of a sequence of three measurements. Since complementary partitions satisfy Eq.~\eqref{eq:sumrule}, only four representatives need to be considered, which we choose as $C=\emptyset,\{1\},\{2\},\{3\}$. To express the corresponding correlations in terms of experimentally accessible quantities, we introduce the notation
\begin{eqnarray}
Q &=& \langle q_1q_2q_3\rangle, 
\nonumber\\
X_1 &=& \langle p_1q_2q_3\rangle, \ 
X_2 = \langle q_1p_2q_3\rangle, \ 
X_3 = \langle q_1q_2p_3\rangle, \nonumber\\
Y_1 &=& \langle q_1p_2p_3\rangle, \
Y_2 = \langle p_1q_2p_3\rangle, \  
Y_3 = \langle p_1p_2q_3\rangle, \nonumber\\
Z &=& \langle p_1p_2p_3\rangle.
\label{eq:three_pointer_correlations}
\end{eqnarray}
The GP associated with a given partition can be obtained from the real and imaginary parts of the corresponding complex correlation.

For the conventional partition $C=\emptyset$, the three pointers are associated with the observables $a_1,a_2,a_3$. The resulting GP is
\begin{eqnarray}
\Gamma_{\emptyset} & = & \operatorname{atan2}\left[
X_1+X_2+X_3-\frac{Z}{4v^2}, \right. 
\nonumber\\
 & & \left. 2vQ-\frac{Y_1+Y_2+Y_3}{2v} \right].
\label{eq:phase_empty}
\end{eqnarray}
For $C=\{1\}$, the first pointer is associated with
$a_1^\dagger$, whereas the remaining two are associated
with $a_2$ and $a_3$. The corresponding GP is
\begin{eqnarray}
\Gamma_{\{1\}} & = & \operatorname{atan2}\left[
-X_1+X_2+X_3+\frac{Z}{4v^2}, \right. 
\nonumber\\
 & & \left. 2vQ+\frac{-Y_1+Y_2+Y_3}{2v} \right].
\label{eq:phase_1}
\end{eqnarray}
The two cases $C=\{2\}$ and $C=\{3\}$, corresponding to the loops $\textrm{i} \rightarrow 1\rightarrow3\rightarrow
\textrm{f}\rightarrow2\rightarrow\textrm{i}$ and $\textrm{i} \rightarrow 1 \rightarrow 2 \rightarrow
\textrm{f} \rightarrow 3 \rightarrow \textrm{i}$, respectively, are obtained by changing the signs associated with the corresponding pointer. The four partitions $\{ 1,2 \}, \{ 1,3 \}, \{ 2,3 \}$, and $\{ 1,2,3 \}$ are the complementary choices and satisfy Eq.~\eqref{eq:sumrule}. Thus, once the eight moments in
Eq.~\eqref{eq:three_pointer_correlations} are estimated,
the family of GPs associated with all partitions of a
three-measurement sequence can be reconstructed through
different linear combinations of these moments. Note that  $\operatorname{atan2}(y,x)$ denotes the two-argument arctangent, ensuring that the phase is determined within the correct quadrant. 

To illustrate the physical significance of the different partitions, we consider an example involving sequential polarization projections onto horizontal, vertical, and linearly polarized states, i.e., $\mathcal P_1 = \ket{H}\bra{H}$, $\mathcal P_2=\ket{V}\bra{V}$, and $\mathcal P_3=\ket{\theta}\bra{\theta}$, respectively, where $\ket{\theta}=\cos\theta\ket{H}+\sin\theta\ket{V}$ with $0<\theta<\pi/2$. We take the pre- and post-selected states to be $\ket{\Psi_{\rm i}} = \frac{1}{\sqrt{2}}(\ket{H}+\ket{V})$ and $\ket{\Psi_{\rm f}} = \frac{1}{\sqrt{2}}(\ket{H}+i\ket{V})$. The conventional partition $C=\emptyset$, corresponding to the closed sequence $\ket{\Psi_{\rm i}} \rightarrow \ket{H} \rightarrow \ket{V} \rightarrow\ket{\theta} \rightarrow \ket{\Psi_{\rm f}} \rightarrow\ket{\Psi_{\rm i}}$, contains the vanishing overlap $\langle V|H\rangle=0$, and its GP is therefore undefined. In contrast, the partitions $C=\{1\}$ and $C=\{2\}$ generate closed sequences that avoid this orthogonality and yield well-defined GPs, $\Gamma_{\{1\}}=-\theta$ and $\Gamma_{\{2\}}=\frac{\pi}{2}-\theta$. This example illustrates that different partitions of the same sequence of polarization measurements can give rise to distinct GPs, including cases where a phase is well defined for one partition but undefined for another. Notably, the mixed pointer correlations associated with $C=\{1\}$ and $C=\{2\}$ provide access to well-defined GPs even though the conventional sequential weak value $(\mathcal{P}_3\mathcal{P}_2\mathcal{P}_1)_w$ vanishes. In this way, the time-symmetric structure of the two-state vector formalism allows different geometric phases to be accessed within the same temporal sequence of measurements.

The example also illustrates how the orthogonality of consecutive projectors imposes constraints on the experimentally accessible pointer correlations. In particular, since $(\mathcal P_3\mathcal P_2\mathcal P_1)_w=0$, the correlation $\langle a_1a_2a_3\rangle$ vanishes at order $g^3$. Using Eq.~\eqref{eq:phase_empty}, this implies
\begin{eqnarray}
Q-\frac{Y_1+Y_2+Y_3}{4v^2}&=&0,
\nonumber \\
X_1+X_2+X_3-\frac{Z}{4v^2}&=&0.
\end{eqnarray}
These relations hold to leading order in the weak-coupling expansion and provide experimentally testable constraints on the pointer correlations. In contrast, the mixed correlations associated with $C=\{1\}$ and $C=\{2\}$ have nonvanishing leading-order contributions and allow the corresponding GPs to be reconstructed. This polarization setting is suitable for implementing our scheme both with single photons, using sequential weak-measurement techniques \cite{piacentini16,kim18}, and with classical optical fields, for which analogous weak-measurement phenomena have been demonstrated using spatial degrees of freedom as pointers \cite{dennis12,dhara25}. Our results therefore suggest a common framework for investigating partition-dependent GPs in both quantum and classical optics.

\textit{Conclusion.}---We have established a general connection between sequential weak measurements and GPs associated with arbitrarily long sequences of one-dimensional projectors. A suitably defined complex correlation of independently coupled pointers yields the sequential weak value of the complete projector sequence in the weak-coupling limit, allowing its GP to be reconstructed without intermediate projective filtering. The underlying mechanism relies on constructive and destructive interference in the pointer correlations, which selectively extracts contributions from the ket and bra sides of the post-selected amplitude. By considering mixed correlations of complex pointer observables and their Hermitian conjugates, we further obtain a family of GPs associated with different partitions of the measurement sequence. These results reveal how sequential weak measurements encode geometric information about alternative measurement histories within the two-state vector formalism.

\section*{Acknowledgements}
I.D. acknowledges support from the National Council for Scientific and Technological Development (CNPq) and the Erasmus+KA107 International Credit Mobility framework, financed by the European Commission. E.S. acknowledges support from the Swedish Research Council (VR), Grant No. 2025-05249.


\begin{thebibliography}{99}

\bibitem{pancharatnam56} S. Pancharatnam, 
Generalized theory of interference, and its applications - Part I. Coherent pencils, 
Proc. Indian Acad. Sci. - Sect. A {\bf 44}, 247 (1956).

\bibitem{berry84} M. V. Berry, 
Quantal phase factors accompanying adiabatic changes, 
Proc. R. Soc. London, Ser. A {\bf 392}, 45 (1984).

\bibitem{aharonov87} Y. Aharonov and J. Anandan, 
Phase change during a cyclic quantum evolution, 
Phys. Rev. Lett. {\bf 58}, 1593 (1987). 

\bibitem{ramaseshan86} S. Ramaseshan, and R. Nityananda, 
The interference of polarized light as an early example of Berry's phase, 
Curr. Sci. {\bf 55}, 1225  (1986) . 

\bibitem{berry87} M. V. Berry, 
The adiabatic phase and Pancharatnam’s phase for polarized light, 
J. Mod. Opt. {\bf 34}, 1401 (1987).

\bibitem{samuel88} J. Samuel and R. Bhandari, 
General setting for Berry's phase, 
Phys. Rev. Lett. {\bf 60}, 2339 (1988). 

\bibitem{benedict89} M. G. Benedict and L. Gy. Feh\'er, 
Quantum jumps, geodesics, and the topological phase, 
Phys. Rev. D {\bf 39}, 3194(R) (1989). 

\bibitem{aharonov64} Y. Aharonov, P. G. Bergmann, and J. L. Lebowitz, 
Time symmetry in the quantum process of measurement, 
Phys. Rev. {\bf 134}, B1410 (1964).

\bibitem{aharonov88} Y. Aharonov, D. Z. Albert, and L. Vaidman, 
How the result of a measurement of a component of the spin of a spin-$\frac{1}{2}$ particle can turn out to be 100, 
Phys. Rev. Lett. {\bf 60}, 1351 (1988).

\bibitem{dressel15} J. Dressel, 
Weak Values as Interference Phenomena, 
Phys. Rev. A {\bf 91}, 032116 (2015).

\bibitem{niu23} J. Li, Y. Niu, X. Wang, L. Qin, and X.-Q. Li, 
Quantum-coherence-free precision metrology by means of difference-signal amplification, 
Sci. Rep. {\bf 13}, 4688 (2023).

\bibitem{hallaji17} M. Hallaji, A. Feizpour, G. Dmochowski, J. Sinclair, and A. M. Steinberg, 
Weak-value amplification of the nonlinear effect of a single photon, 
Nat. Phys. {\bf 13}, 540 (2017).

\bibitem{lundeen05} J. S. Lundeen and K. J. Resch, 
Practical measurement of joint weak values and their connection to the annihilation operator, 
Phys. Lett. A {\bf 334}, 337 (2005). 

\bibitem{mitchison07} G. Mitchison, R. Jozsa, and S. Popescu, 
Sequential weak measurement, 
Phys. Rev. A {\bf 76}, 062105 (2007).

\bibitem{sjoqvist06} E. Sj\"oqvist,  
Geometric phase in weak measurements, 
Phys. Lett. A {\bf 359}, 187 (2006).

\bibitem{mukunda93} N. Mukunda and R. Simon, 
Quantum kinematic approach to the geometric phase. I. General formalism, 
Ann. Phys. {\bf 228}, 205 (1993).

\bibitem{griffiths84} R. B. Griffiths,
Consistent histories and the interpretation of quantum mechanics,
J. Stat. Phys. {\bf 36}, 219 (1984).

\bibitem{gellmann90} M. Gell-Mann and J. B. Hartle,
Quantum mechanics in the light of quantum cosmology,
in Complexity, Entropy, and the Physics of Information,
edited by W. H. Zurek (Addison-Wesley, Reading, MA, 1990),
p. 425.

\bibitem{piacentini16} F. Piacentini, A. Avella, M. P. Levi, M. Gramegna, G. Brida, I. P. Degiovanni, E. Cohen, R. Lussana, F. Villa, A. Tosi, F. Zappa, and M. Genovese, 
Measuring incompatible observables by exploiting sequential weak values, 
Phys. Rev. Lett. {\bf 117}, 170402 (2016). 

\bibitem{kim18} Y. Kim, Y.-S. Kim, S.-Y. Lee, S.-W. Han, S. Moon, Y.-H. Kim, and Y.-W. Cho, 
Direct quantum process tomography via measuring sequential weak values of incompatible observables,
Nat. Commun. {\bf 9}, 192 (2018). 

\bibitem{dennis12} M. R. Dennis and J. B. G\"otte, 
The analogy between optical beam shifts and quantum weak measurements, 
New J. Phys. {\bf 14}, 073013 (2012).

\bibitem{dhara25} R. Dhara, S. Guchhait, M. Sarkar, S. Ashutosh, N. Modak, and N. Ghosh, Classical optical realization of a joint weak measurement through optical beam shifts, 
Phys. Rev. A {\bf 112}, 023524 (2025).

\end{thebibliography}
\end{document}